\documentclass[sigconf]{acmart}

\usepackage{pgfplots}
\usepackage{pgfplotstable}
\pgfplotsset{compat=newest}
\usepackage{graphicx}
\usepackage{cleveref}
\usepackage{enumitem}
\usepackage{url}
\usepackage{hyperref}
\usepackage{pgfplots}
\usepackage{multirow}
\usepackage{algorithm}
\usepackage{algpseudocode}
\usepackage{booktabs}  %
\usepackage{tabularx}  %
\usepackage{amsmath}   %
\usepackage{booktabs}
\usepackage{multirow}
\usepackage{pifont}
\usepackage{threeparttable}
\usepackage{fontawesome5}
\usepackage{xcolor}
\newcommand{\yes}{\textcolor[HTML]{228B22}{\faCheck}} %
\newcommand{\no}{\textcolor[HTML]{B22222}{\faTimes}}  %

\definecolor{acc}{RGB}{75,143,217}
\definecolor{mcc}{RGB}{237,129,55}

\AtBeginDocument{%
  }

\setcopyright{acmlicensed}
\copyrightyear{2018}
\acmYear{2018}
\acmDOI{XXXXXXX.XXXXXXX}
\acmConference[Conference acronym 'XX]{Make sure to enter the correct
  conference title from your rights confirmation email}{June 03--05,
  2018}{Woodstock, NY}

\acmISBN{978-1-4503-XXXX-X/2018/06}

\makeatletter
\patchcmd{\@mkauthors@iii}
  {\leavevmode\lineskip=1pc\relax\centering\hspace*{-1em}}
  {\centering\lineskip=9.4ex\relax
   \author@bx@wd=0.31\textwidth\relax
   \author@bx@sep=0pt\relax\noindent}
  {}{\PackageWarning{main}{Custom ACM author spacing could not be applied}}
\makeatother

\begin{document}

\title{Multi-Scale Frequency Domain Learning for High-Frequency Trading via Hierarchical Reinforcement Learning}

\author{Yu Liu}
\affiliation{%
  \institution{\textit{East China Normal University}}
  \city{Shanghai}
  \country{China}}
\email{yuliu@stu.ecnu.edu.cn}

\author{Zhuoying Li}
\affiliation{%
  \institution{\textit{East China Normal University}}
  \city{Shanghai}
  \country{China}}
\email{zhuoyingli@stu.ecnu.edu.cn}

\author{Ian Miao}
\affiliation{%
  \institution{\textit{Stony Brook University}}
  \city{New York}
  \country{United States}}
\email{yilin.miao.1@gmail.com}

\author{Cen Chen}
\authornote{Corresponding Author.}
\affiliation{%
  \institution{\textit{East China Normal University}}
  \city{Shanghai}
  \country{China}}
\email{cenchen@dase.ecnu.edu.cn}

\author{Dawei Cheng}
\affiliation{%
  \institution{\textit{Tongji University}}
  \city{Shanghai}
  \country{China}}
\email{dcheng@tongji.edu.cn}

\author{Yuqi Liang}
\affiliation{%
  \institution{\textit{Seek Data Group, Emoney Inc.}}
  \city{Shanghai}
  \country{China}}
\email{roly.liang@seek-data.com}

\begin{abstract}
High-frequency trading (HFT) is challenging due to abrupt regime shifts, strong non-stationarity, and noisy signals. Existing reinforcement learning methods often learn a single policy over heterogeneous market conditions and rely mainly on time-domain representations, limiting their ability to capture regime-dependent trading patterns. We propose \textbf{MedalHFT}, a hierarchical multi-agent reinforcement learning framework with multi-scale frequency-domain market observation and memory-augmented coordination. MedalHFT first applies a Market-Adaptive Decomposition (MAD) module to segment high-frequency data into regime-consistent states defined by trend, volatility, and liquidity, allowing expert agents to learn specialized policies on homogeneous subsets. A manager agent then aggregates expert action values with a dual-memory mechanism that retrieves recent coordination traces and persistent cross-regime allocation patterns, improving robustness under non-stationary markets. In parallel, a market observer extracts hierarchical spectral representations from multi-scale factor sequences via  Fast Fourier Transform (FFT) and provides them to expert and manager agents, capturing cross-scale trend, structural, and execution dynamics. Experiments on six major cryptocurrency markets demonstrate that MedalHFT consistently improves profitability and risk-adjusted returns over strong baselines. We further release a multi-asset, multi-scale high-frequency cryptocurrency dataset with factor mining tools. 
\end{abstract}




\received{20 February 2007}
\received[revised]{12 March 2009}
\received[accepted]{5 June 2009}

\maketitle

\section{Introduction}
Traditional quantitative strategies use hand-crafted rules to trigger trades under predefined technical conditions~\cite{virlics2013investment, lee2017cryptocurrency}, but such rules are brittle in high-frequency trading (HFT), where algorithms exploit short-lived inefficiencies through rapid order placement and cancellation~\cite{arevalo2016high, chen2019investment}. 
This setting is highly non-stationary, with market states shifting quickly across trend, volatility, and liquidity regimes~\cite{ almeida2023systematic, arevalo2016high}.
Reinforcement Learning (RL) provides a natural framework for sequential trading by optimizing long-term rewards under transaction costs and risk exposure, but its use in HFT remains difficult~\cite{chen2019application}. 
Existing methods typically suffer from three limitations: (1) they train a single policy over heterogeneous regimes, weakening specialization~\cite{qin2024earnhft}; (2) they rely on time-domain sequence representations that are fragile under low signal-to-noise ratios and microstructure noise~\cite{zhang2023towards}; (3) and they fail to exploit multi-scale spectral structure, making it hard to distinguish persistent trends and structural shifts from transient fluctuations~\cite{zhang2025f}.

\begin{figure*}[t]
    \centering
    \includegraphics[width=\textwidth]{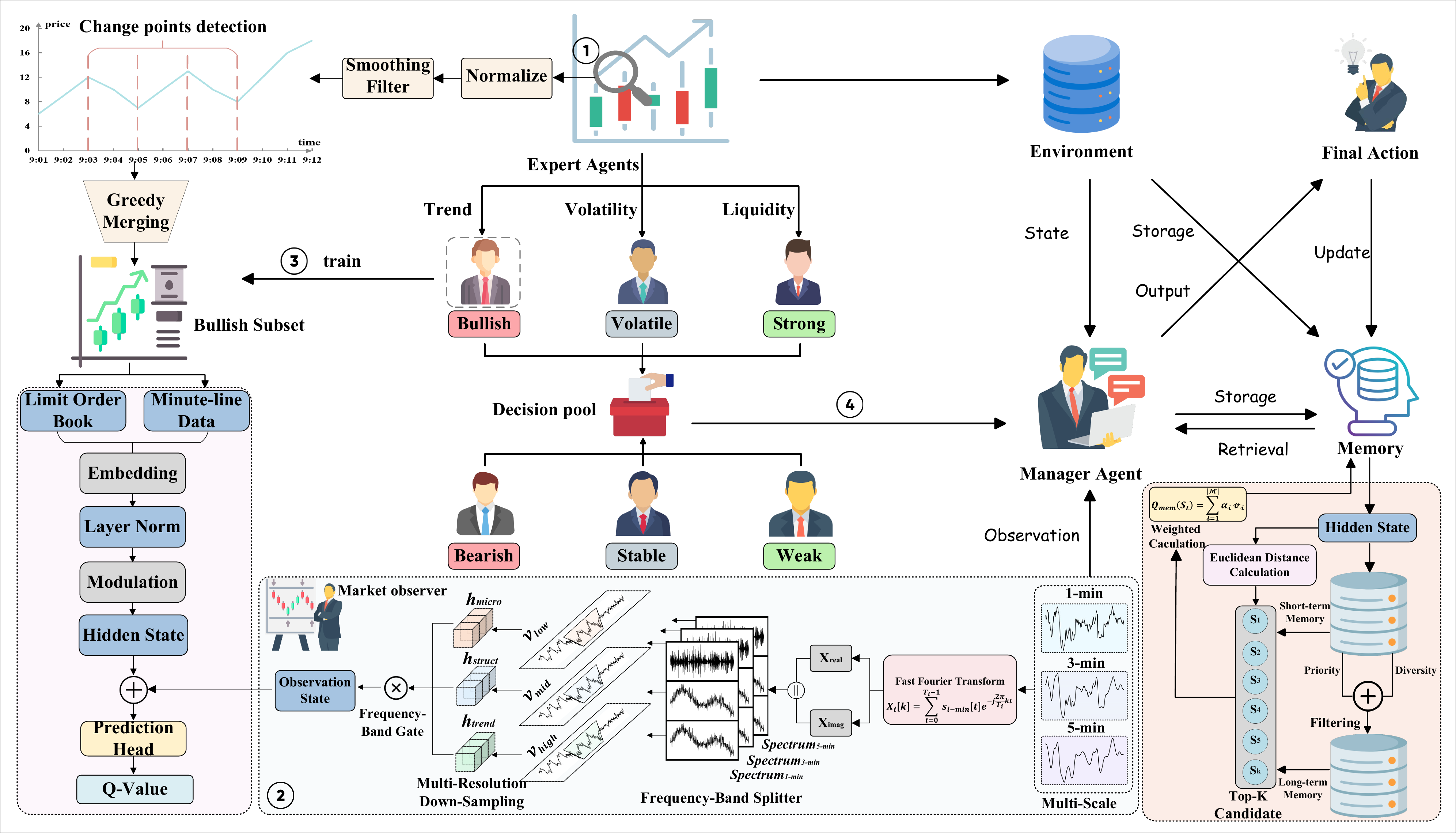}
    \caption{
    Overview of the MedalHFT framework.
    \textbf{(1)} Represents the market adaptive decomposition process.
    \textbf{(2)} A market observer extracts multi-scale and multi-frequency representations to provide state-aware contextual signals.
    \textbf{(3)} In stage~1, expert agents are trained on the resulting specialized subsets, each focusing on distinct market characteristics.
    \textbf{(4)} In stage~2, a manager agent dynamically coordinates expert outputs and aggregates their decisions to generate the final trading action. The dual-memory module provides short- and long-term coordination references for robust manager learning.}
    \label{fig:framework}
\end{figure*}

To address these challenges, we propose \textbf{MedalHFT}, a hierarchical multi-agent reinforcement learning framework. As illustrated in Figure~\ref{fig:framework}, MedalHFT integrates regime-aware data decomposition, hierarchical frequency-domain market observation, and dual-memory-based expert coordination into a unified trading architecture. The Market-Adaptive Decomposition (MAD) module partitions high-frequency streams into regime-consistent intervals according to trend, volatility, and liquidity, producing state-homogeneous subsets for specialized expert agents. A market observer concurrently transforms multi-scale price sequences into hierarchical spectral representations via FFT and gated frequency-band fusion, capturing low-frequency trends, mid-frequency structural variations, and high-frequency microstructure fluctuations. 
Expert agents learn state-specific trading policies, while a dual-memory manager aggregates their action values by retrieving recent coordination records and persistent cross-regime allocation patterns, improving robustness under non-stationary market conditions.  
The main contributions are summarized as follows:
\begin{itemize}[left=0pt]
    \item We propose MedalHFT, a hierarchical multi-agent reinforcement learning framework for HFT that unifies multi-expert policy learning, hierarchical spectral market observation, and memory-augmented expert coordination.

    \item We design three complementary components to handle non-stationary market regimes: the MAD module that generates regime-consistent training subsets via change-point detection and greedy refinement, the market observer that extracts hierarchical frequency-domain representations through gated spectral fusion, and a dual-memory module that stabilizes expert aggregation by retrieving recent coordination traces and long-term cross-regime allocation patterns.

    \item MedalHFT achieves state-of-the-art performance across multiple cryptocurrency datasets and demonstrates strong profitability and risk control in an enterprise-level backtesting environment.

    \item We release a multi-asset high-frequency cryptocurrency dataset with order-book signals, minute-level data, and factor construction tools to support reproducible HFT research.
\end{itemize}

\section{Related Work}

Fundamental methods estimate asset value, while technical methods design rule-based entry and exit signals from historical price patterns~\cite{fama1970efficient}. 
Such handcrafted rules can work in stable markets but are difficult to adapt to rapidly changing trading markets~\cite{zhou2021high, du2024explainable}. 
Recent deep learning methods formulate trading as price prediction or trend classification, with models such as MDGNN~\cite{qian2024mdgnn} and CausalStock~\cite{li2024causalstock} improving forecasts through dynamic graph network or temporal causal modeling. 
However, forecasting objectives are not directly aligned with realized trading performance, and often neglect transaction costs and risk control~\cite{duan2022optimal, yang2026dynamic}.

RL enables direct optimization of sequential trading under delayed rewards and transaction costs~\cite{pricope2021deep}. Early methods applied DQN and PPO~\cite{mnih2015human, schulman2017proximal} to learn trading policies from historical states, while later approaches incorporated sequence encoders for temporal modeling, such as CLSTM-PPO~\cite{zou2024novel}.
Despite these advances, most methods still learn a single policy over heterogeneous market conditions, which is fragile in HFT where regimes shift rapidly and short-horizon signals are noisy and weakly stationary~\cite{jia2019quantitative}.
Hierarchical and multi-agent RL methods improve adaptability by decomposing trading decisions into specialized sub-policies. 
MetaTrader~\cite{niu2022metatrader} and EarnHFT~\cite{qin2024earnhft} train multiple experts and select one according to market conditions. 
MacroHFT~\cite{zong2024macrohft} further aggregates sub-agent decisions through dynamic routing. 
Existing methods still depend on coarse regime partitions and time-domain features, limiting their ability to capture regime boundaries and structural shifts in HFT.

\subsection{Background Knowledge for HFT}

\noindent \textbf{Limit Order Book (LOB):} The LOB characterizes the microstructure of the market, reflecting the buy and sell prices and quantities at different levels in the order book.
Formally, a $N$-level LOB at time $t$ is denoted as $LOB_t = \{(p_t^b, q_t^b), (p_t^a, q_t^a)\}_{i=1}^{N}$, where $p_t^b$ and $p_t^a$ represent the bid and ask prices at the $i$-th level, respectively, and $q_t^b$ and $q_t^a$ correspond to the trading quantities at those levels.

\noindent \textbf{Technical Indicators:} We derive financial factors that capture market dynamics from the raw LOB data and minute-level price data. 
A comprehensive list of the technical indicators used in our study is provided in Appendix~\ref{sec:appendix_indicators}.

\subsection{Hierarchical Reinforcement Learning}

We formulate high-frequency trading as a Markov Decision Process (MDP) 
\(\mathcal{M}=\langle \mathcal{S}, \mathcal{A}, P, R, \gamma \rangle\), 
where \(\mathcal{S}\) is the state space, \(\mathcal{A}\) is the action space, 
\(P\) is the transition kernel, \(R\) is the reward function, and 
\(\gamma \in (0,1)\) is the discount factor. 
At each time step \(t\), the agent observes a market state \(s_t\), takes a trading action \(a_t\), receives a reward \(r_t\) reflecting net trading profit after costs, and transitions to the next state. 
The action-value function is defined as:
\begin{equation}
    Q(s_t,a_t)
    =
    \mathbb{E}_{\pi}
    \left[
        \sum_{k=0}^{\infty} \gamma^k r_{t+k}
        \mid s_t,a_t
    \right] .
\end{equation}
The optimal policy selects actions that maximize the optimal action-value function:
$\pi^*(s)=\arg\max_{a\in\mathcal{A}} Q^*(s,a)$.

\noindent \textbf{Stage~1 state \(s_{l,t}\)} combines current observations, historical context, multi-scale features, and position information. 
Specifically, \(s_{l,t}^{1}\) encodes the current LOB and OHLCV\footnote{\url{https://en.wikipedia.org/wiki/Open-high-low-close_chart}} snapshot, \(s_{l,t}^{2}\) summarizes market dynamics, and \(s_{l,t}^{3}\) captures OHLCV and factor representations at 1-, 3-, and 5-minute resolutions. 

\noindent \textbf{Stage~1 action \(a_i\)} denotes the trading decision of the \(i\)-th expert agent. 
Given state \(s\), the expert selects the action with the largest Q-value:
$a_i(s)=\arg\max_{a\in\mathcal{A}} Q_i(s,a)$.
If \(a_i>P_t\), a buy order is executed and the position is updated to \(P_{t+1}=1\); if \(a_i<P_t\), a sell order is executed and the position is updated to \(P_{t+1}=0\); otherwise, the position remains unchanged.

\noindent \textbf{Stage~1 reward \(r_{l,t}\)} measures the net value change after transaction costs:
$r_{l,t}
=
\left(
a_i\left(p_{t+1}^{c}-p_t^{c}\right)
-
\delta |a_i-P_t|
\right)m,
$
where \(p_t^{c}\) is the close price, \(\delta\) is the transaction cost rate, and \(m\) is the position size.

\noindent \textbf{Stage~2 state \(s_{h,t}\)} represents the macro-level market context used by the manager.

\noindent \textbf{Stage~2 action \(a_t\)} is the decision produced by the manager agent. 
The manager generates an expert-weight vector 
\(\boldsymbol{w}=[w_1,\ldots,w_N]\), where \(N\) is the number of expert agents. 
The action is selected by aggregating expert Q-values:
$a_t(s)=
\arg\max_{a\in\mathcal{A}}
\left(
\sum_{i=1}^{N} w_i Q_i(s,a)
\right)$.

\noindent \textbf{Stage~2 reward \(r_{h,t}\)} is defined as the manager-level net trading reward:
$r_{h,t}
=
\left(
a_t\left(p_{t+1}^{c}-p_t^{c}\right)
-
\delta |a_t-P_t|
\right)m$.

\begin{algorithm}[t]
\caption{Trend Decomposition Process with the MAD}
\label{alg:trend_decomp}
\begin{algorithmic}[1]

\State \textbf{Input:}
$\{p_t\}_{t=1}^T$: price series,
$\lambda$: Penalty, $\theta_{\mathrm{avg}}$: Mean threshold, $\theta_{\mathrm{slope}}$: Slope threshold, $\mathcal{K}$: Kernel function

\vspace{0.4em}
\State \centerline{\textbf{Step 1: Preprocess}}
\State $\tilde{p}_t \gets \mathrm{Smooth}(\mathrm{Normalize}(p_t))$

\vspace{0.4em}
\State \centerline{\textbf{Step 2: Apply PELT Algorithm}}

\State Define minimum cost for any interval $(\tau,t]$:
\[
\mathcal{C}_{\mathcal{K}}(\tau,t)
=
\min_{\mu}
\sum_{s=\tau+1}^{t}
\mathcal{K}\!\left(\tilde{p}_s - \mu\right)
\]
where $\mu$ is the optimal segment representative.

\State Initialize gross cost $F(0)=0$, candidate set $\mathcal{R} \gets \{0\}$

\For{$t = 1$ \textbf{to} $T$}
    \State Compute optimal cost:
    \[
    F(t)
    =
    \min_{\tau \in \mathcal{R}_{t-1}}
    \big(
    F(\tau) + \mathcal{C}_{\mathcal{K}}(\tau,t) + \lambda
    \big)
    \]
    \State Store optimal predecessor $\tau^\ast(t)$ and update $\mathcal{R}$:
    \[
    \mathcal{R}_t =
    \Big\{
    \tau \in \mathcal{R}_{t-1} \cup \{t\}
    \;\big|\;
    F(\tau) + \mathcal{C}_{\mathcal{K}}(\tau,t) + \lambda
    \le F(t)
    \Big\}
    \]
\EndFor

\vspace{0.4em}
\State \centerline{\textbf{Step 3: Post-hoc Segment Refinement}}

\State Initialize refined set $\mathcal{S} \gets \{\tau_1\}$
\For{each consecutive pair $(\tau_i,\tau_{i+1}) \in \mathcal{R}$}
    \State Compute segment statistics:
    \[
    \bar{m}_i = \mathrm{Mean}(\tilde{p}_{\tau_i+1:\tau_{i+1}}), \quad
    \bar{g}_i = \mathrm{Slope}(\tilde{p}_{\tau_i+1:\tau_{i+1}})
    \]
    \If{$|\bar{m}_i - \bar{m}_{i-1}| < \theta_{\mathrm{avg}}$
    \textbf{or}
    $|\bar{g}_i - \bar{g}_{i-1}| < \theta_{\mathrm{slope}}$}
        \State $\mathcal{S} \gets \mathcal{S} \cup \{\tau_{i+1}\}$
    \EndIf
\EndFor

\State \textbf{Output:} trend segments $\mathcal{S}$ and trend labels
\end{algorithmic}
\end{algorithm}

\section{Method}

\subsection{Market State Adaptive Decomposition}\label{sec:decomposition}

High-frequency markets exhibit strong non-stationarity and distributional drift, making it difficult for a single RL policy to generalize across heterogeneous market regimes~\cite{zou2024novel}. 
Recent multi-agent trading methods alleviate this issue by training specialized sub-agents on state-conditioned data~\cite{qin2024earnhft}, but they often rely on fixed-length windows and heuristic labels, such as endpoint slopes for trend estimation~\cite{zong2024macrohft}. 
Such coarse partitioning may split temporally coherent regimes or mix distinct market states, leading to noisy supervision for expert policy learning.
To obtain state-consistent training subsets, we propose Market State Adaptive Decomposition (MAD), which partitions high-frequency data according to trend, volatility, and liquidity regimes. 
Algorithm~\ref{alg:trend_decomp} illustrates the process of trend decomposition, MAD first normalizes the price series and suppresses microstructure noise with a Butterworth low-pass filter:
$\tilde{p}_t=\mathrm{Filter}_{N,W_n}(p_t)$,
where \(N\) is the filter order and \(W_n\) is the normalized cutoff frequency. 
MAD then applies PELT change-point detection~\cite{killick2012optimal} to obtain an initial segmentation by minimizing
\begin{equation}
F(t)=
\min_{\tau\in\mathcal{R}_{t-1}}
\left[
F(\tau)+\mathcal{C}_{\mathcal{K}}(\tau,t)+\lambda
\right],
\end{equation}
where \(\mathcal{R}_{t-1}\) is the candidate breakpoint set and \(\lambda\) controls the penalty for model complexity. 
The segment cost is defined in a kernelized form:
$\mathcal{C}_{\mathcal{K}}(\tau,t)
=
\min_{\mu}
\sum_{s=\tau+1}^{t}
\mathcal{K}\!\left(\tilde{p}_s-\mu\right)$,
where \(\mu\) denotes the optimal segment representative and \(\mathcal{K}\) specifies the discrepancy measure. 
To reduce over-fragmentation, MAD further performs greedy refinement by merging adjacent segments whose mean deviation or slope discrepancy is below a predefined threshold. 
The same procedure is applied to volatility and liquidity signals, producing regime-consistent subsets for expert-agent training.

\subsection{Market Observer}

High-frequency markets contain multi-resolution signals, yet existing trading models often rely on single-scale or purely time-domain representations~\cite{li2024developing}. 
These representations are vulnerable to non-stationarity, volatility, and microstructure noise, even with recurrent encoders such as LSTMs. 
We therefore introduce a market observer that builds representations from 5-, 3-, and 1-minute sequences to capture persistent trends, intermediate micro-trends, and short-term volatility~\cite{tao2017k}. 
The resulting multi-scale signals are transformed into the frequency domain and fused to provide robust context for downstream trading decisions.

\subsubsection{Time-Domain to Frequency-Domain Transformation}

The market observer projects multi-scale temporal signals \(s_{l,t}^{3}\) into the frequency domain through the FFT~\cite{cooley1965algorithm}.

\begin{equation}
\small
    X_i[k]
    = \sum_{t=0}^{T_i-1}
    s_{i\mathrm{-min}}[t]\,
    e^{-j \frac{2\pi}{T_i} k t},
    k = 0,\dots,T_i-1,\; i \in \{1,3,5\}.
\end{equation}
$s_{i\mathrm{-min}} \in \mathbb{R}^{B \times T_i \times D}$ denotes the time-domain input with batch size $B$, temporal length $T_i$ and feature dimension $D$.
To preserve complete spectral information, we concatenate the real and imaginary parts into a real-valued vector to reconstruct the frequency spectrum~\cite{piao2024fredformer}:
\begin{equation}
    \mathrm{spec}_i 
    = \mathrm{GELU}(\mathbf{W}
      \big[\, X_i^{\mathrm{real}} \,\|\, X_i^{\mathrm{imag}} \,\big] + \mathbf{b}), 
      \quad i \in \{1,3,5\},
\end{equation}
where \( \mathrm{spec}_i \in \mathbb{R}^{B \times F \times H} \), \(F\) represents the spectral dimension and \(H\) denotes the hidden dimension, $\|$ denotes concatenation.

\subsubsection{Tri-Frequency Expert Networks}
We divide the spectrum representing the $i$-th time scale into contiguous and non-overlapping frequency bands: $0 = b_0 < b_1 < \cdots < b_N = F$, where each band is represented by the index set
$
\mathcal{B}_k \;=\; \{\, b_{k-1}, \ldots, b_k - 1 \,\}
$. 
This allows independent processing of each block-band slice. In our study, we set $N = 3$ and choose $
b_k = \left\lfloor \frac{k}{N} F \right\rfloor  $.  
Band-Specific bottleneck allocation is defined as follows: let $f_k = \tfrac{1}{2}\,(b_{k-1} + b_k)$ be the center frequency of band $k$. We allocate a bottleneck width $r_k$:
\begin{equation}
r_k = \Big\lfloor r_{\min} + (r_{\max} - r_{\min}) \Big(1 - \frac{f_k}{F}\Big)^p \Big\rfloor,
\end{equation}
where $r_{\min}$, $r_{\max}$, and $p$ are hyper-parameters controlling the curvature. Lower bands receive wider $r_k$, while higher bands shrink toward $r_{\min}$. 
Through this process, we obtain frequency-band representations associated with different spectral energy densities~\cite{zhang2025f}, corresponding to low-, mid-, and high-frequency components.
Let $j \in \mathcal{J} = \{\mathrm{low},\, \mathrm{mid},\, \mathrm{high}\}$ denote the set of frequency bands.
A band-wise downsampling operator is then applied to emphasize dominant spectral modes while suppressing localized oscillations:
\begin{equation}
Z_{i,j}
=
\mathrm{LayerNorm}
\!\left(
\mathrm{Downsample}\!\left( b_{i,j} \right)
\right) \in \mathbb{R}^{B \times H}.
\end{equation}
Here, $\mathrm{LayerNorm}$ performs normalization across spectral channels, which stabilizes optimization and improves representation robustness.
We aggregate embeddings across temporal scales within each frequency band and project them into dedicated subspaces capturing trend, structural, and microstructure dynamics:
\begin{equation}
\label{eq:frequency_fusion}
h_{j}
=
\mathrm{GELU}(\mathbf{W}
\big[
Z_{1,j} \,\|\, Z_{3,j} \,\|\, Z_{5,j}
\big]
+ \mathbf{b})\  \in \, \mathbb{R}^{B \times H}.
\end{equation}

\subsubsection{Frequency-Band Gating}

To enable regime-conditioned selection over spectral representations, we introduce a frequency-band gating mechanism that adaptively modulates the contribution of tri-frequency components.
The proposed gate controlls the activation strength of entire frequency subspaces based on the prevailing market context.
Let
\(
h_{\mathrm{freq}}
=
[\, h_{\mathrm{low}},\, h_{\mathrm{mid}},\, h_{\mathrm{high}} \,]
\in \mathbb{R}^{B \times H \times N}
\)
denote the stacked representations corresponding to trend, structural-, and micro-frequency bands. 
The gating network outputs a normalized importance vector
\(
\boldsymbol{\alpha} \in \mathbb{R}^{B \times N}
\) via
\(
\boldsymbol{\alpha}
=
\mathrm{Softmax}\!\left(
\mathrm{FFN}\!\left(h_{\mathrm{freq}}\right)
\right)
\)
to compute the final representation:
\begin{equation}
h_{\mathrm{market}}
=
\sum_{j \in \mathcal{J}}
\alpha_j \, h_j
=
h_{\mathrm{freq}} \, \boldsymbol{\alpha} \ \in \mathbb{R}^{B \times H}.
\end{equation}
This mechanism is used to adaptively adjusts its spectral focus, and this observed frequency domain information will be provided to expert agents and the manager agent.

\subsection{Expert-Policy: Specialized Agents for Decomposed States}

Each expert agent is implemented with a dueling DDQN architecture, which reduces Q-value overestimation by decoupling action selection and value evaluation~\cite{wang2016dueling}. 

\subsubsection{Expert Agent: Modulating Time-Domain Features with Adaptive Layer Normalization}

The expert agent utilizes time-domain features that are adaptively modulated to enhance decision-making in dynamic market environments. The state of the expert agent \( s_{l,t} = (s_{l,t}^1, s_{l,t}^2, P_t) \) is processed through fully connected layers to extract semantic and contextual features, along with a positional embedding layer that encodes the agent’s current position:
\begin{equation}
    h_s=\psi_1(s_{l,t}^{1}), 
    \quad
    c=\psi_2(s_{l,t}^{2})+\psi_3(P_t),
\end{equation}
where \( \psi_1 \) and \( \psi_2 \) are fully connected layers
and \( \psi_3 \) denotes a positional embedding of the agent’s current position \( P_t \). 
To condition the expert on execution context, we use adaptive normalization:
\begin{equation}
    (\beta,\eta)=\psi_c(c), 
    \quad
    h_{\mathrm{expert}}=\beta \odot \mathrm{LayerNorm}(h_s)+\eta,
\end{equation}
where the scale \( \beta \in \mathbb{R}^{B \times H} \) and shift \( \gamma \in \mathbb{R}^{B \times H}\). \(\odot\) denotes element-wise multiplication.

\subsubsection{Policy Execution via Market-Conditioned Fusion}
\label{sec:policy}

The expert combines its execution-aware state \(h_{\mathrm{expert}}\) with the market observer representation \(h_{\mathrm{market}}\). 
We use a learnable gate to obtain the fused decision representation:
\begin{equation}
    \small
    \lambda_t=\sigma\!\left(\psi_{\lambda}
    \left([h_{\mathrm{expert}}\|h_{\mathrm{market}}]\right)\right),
    \hat{h}_t=
    \lambda_t h_{\mathrm{expert}}
    +(1-\lambda_t)h_{\mathrm{market}},
\end{equation}
where \(\lambda_t\in[0,1]\) controls the contribution of expert-specific and frequency-aware market information. 
The fused representation is fed into a dueling Q-network:
\begin{equation}
    Q_{\theta}(s_t,a)
    =
    V_{\theta}(\hat{h}_t)
    +
    A_{\theta}(\hat{h}_t,a)
    -
    \frac{1}{|\mathcal{A}|}
    \sum_{a'\in\mathcal{A}}
    A_{\theta}(\hat{h}_t,a').
    \label{eq:dueling_q}
\end{equation}
The loss function of is constructed as follows:
\begin{equation}
\small
\begin{split}
\mathcal{L} =\; &
\Bigl(r_t + \gamma\, Q_{\theta^-}\bigl(s_{t+1}, \arg\max_{a'} Q_{\theta}(s_{t+1}, a')\bigr)
- Q_{\theta}(s_t, a_t)\Bigr)^2 \\
& + \alpha\, D_{\mathrm{KL}}\!\left(
\pi_{\theta}(\cdot \mid s_t)\,\|\,\pi_{\mathrm{demo}}(\cdot \mid s_t)
\right),
\end{split}
\label{eq:loss}
\end{equation}
where $Q_{\theta}$ and $Q_{\theta^-}$ denote the online and target networks. 
The first term minimizes the temporal-difference error, which decouples action selection from value evaluation to mitigate overestimation bias. The second term uses Kullback–Leibler divergence~\cite{kullback1951information} to align the learned policy $\pi_{\theta}$ with the expert demonstration $\pi_{\mathrm{demo}}$.
Here, $\pi_{\mathrm{demo}}$ denotes the soft reference policy obtained by applying softmax to the dynamic-programming Q-values computed from the historical price trajectory, transaction costs, and discounted future rewards.

\subsection{Manager-Policy: Memory-Augmented Expert Coordination}
\label{sec:meta_policy}

After training six diverse expert agents, we further introduce a manager agent to coordinate these specialized policies.
Specifically, given the expert policy action-value estimates
$\{Q_i(s,a)\}_{i=1}^{6}$,
the manager outputs a weight vector
$\boldsymbol{\omega} = [\omega_1,\ldots,\omega_6] \in \mathbb{R}^6$,
where $\omega_i \ge 0$ and $\sum_{i=1}^{6} \omega_i = 1$.
The aggregated meta-level action-value function is then computed as:
\(
\label{eq:meta_q}
Q_{\mathrm{meta}}(s,a)
=
\sum_{i=1}^{6}
\omega_i \, Q_i(s,a).
\)
This allows the manager to softly interpolate among expert strategies according to the complex and diverse market context.

\subsubsection{Dual-memory coordination mechanism}
To enable the manager to reuse historically effective expert coordination patterns under recurrent market states, we equip the manager with a dual-memory module that stores historical coordination prototypes. 
For each transition \(t\), each memory item is then represented as
$e_t=
\{
h_t,\,
a_t,\,
\boldsymbol{\omega}_t,\,
\mathbf{Q}^{\mathrm{exp}}_t,\,
\tau_t,\,
p_t
\},$
where \(h_t\) denotes the latent representation of \(s_{h,t}\).
\(\mathbf{Q}^{\mathrm{exp}}_t\in\mathbb{R}^{6\times|\mathcal{A}|}\) contains the Q-values of all experts,
and \(\tau_t\) and \(p_t\) denote the insertion timestamp and priority score.

The short-term memory bank \(\mathcal{M}_{\mathrm{s}}\) stores recent coordination patterns with First-In-First-Out (FIFO) updates, while the long-term bank \(\mathcal{M}_{\mathrm{l}}\) selectively preserves representative prototypes across heterogeneous regimes.
Each new item \(e_t\) is first written into \(\mathcal{M}_{\mathrm{s}}\) and is then evaluated as a candidate for \(\mathcal{M}_{\mathrm{l}}\). Its retention
score is defined as
\begin{equation}
\begin{aligned}
d_t
&=
\min_{e_i\in\mathcal{M}_{\mathrm{l}}}
\left\|
\psi(h_t,\boldsymbol{\omega}_t)
-
\psi(h_i,\boldsymbol{\omega}_i)
\right\|_2,\\
\rho_t
&=
p_t+\lambda_{\mathrm{div}} d_t .
\end{aligned}
\end{equation}
Here, \(\psi(\cdot)\) concatenates the latent state and expert-allocation vector, and \(d_t\) measures the distance from \(e_t\) to its nearest long-term prototype. \(p\) is the item priority. Thus, \(\rho_t\) favors items with high learning priority or low similarity to existing long-term memories, preserving both importance and diversity.

During training, the manager retrieves coordination records from both memory banks. For a stored item \(e_i\) in bank \(b\in\{\mathrm{s},\mathrm{l}\}\), the retrieval score is defined as
\begin{equation}
r_i^{(b)}
=
\frac{
p_i^{\alpha_p}
\exp\!\left(-\beta_b(t-\tau_i)\right)
}{
\|h_t-h_i\|_2^2
}.
\end{equation}
Here, \(\exp[-\beta_b(t-\tau_i)]\) downweights stale memories with a bank-specific decay rate \(\beta_b\).
Therefore, higher scores are assigned to memories that combine high learning priority, temporal relevance, and latent-state similarity to the current market condition.

For each bank \(b\), we keep the top-\(k\) items ranked by \(r_i^{(b)}\) and discard candidates whose stored action differs from \(a_t\). Let \(\mathcal{N}_b\) be the top-\(k\) retrieved items in bank \(b\) whose stored actions match \(a_t\). With \(\alpha_i^{(b)}\) denoting the normalized retrieval weight, the memory output of bank \(b\) is
\begin{equation}
\footnotesize
\alpha_i^{(b)}
=
\frac{r_i^{(b)}}{\sum_{j\in\mathcal{N}_b}r_j^{(b)}+\epsilon},
Q_b^{\mathrm{mem}}
=
\sum_{i\in\mathcal{N}_b}\alpha_i^{(b)} q_i,
\boldsymbol{\omega}_b^{\mathrm{mem}}
=
\sum_{i\in\mathcal{N}_b}\alpha_i^{(b)}\omega_i .
\end{equation}
Here, \(Q_b^{\mathrm{mem}}\) is a retrieved value reference, and \(\boldsymbol{\omega}_b^{\mathrm{mem}}\) is the historical expert-allocation pattern under similar states.

The two banks are fused according to their confidence scores. Let \(c_{\mathrm{s}}\) and \(c_{\mathrm{l}}\) denote the confidence of the short-term and long-term banks, respectively. We define the short-term fusion weight as
\(\eta=c_{\mathrm{s}}/(c_{\mathrm{s}}+c_{\mathrm{l}})\), so the bank with higher confidence contributes more to the final memory output:
\begin{equation}
\small
Q_{\mathrm{mem}}
=
\eta Q_{\mathrm{s}}^{\mathrm{mem}}
+
(1-\eta)Q_{\mathrm{l}}^{\mathrm{mem}},
\quad
\boldsymbol{\omega}_{\mathrm{mem}}
=
\eta\boldsymbol{\omega}_{\mathrm{s}}^{\mathrm{mem}}
+
(1-\eta)\boldsymbol{\omega}_{\mathrm{l}}^{\mathrm{mem}} .
\end{equation}

The loss function of the meta-policy is defined as:

\begingroup
\small
\begin{equation}
\begin{aligned}
&\mathcal{L}
=
\mathcal{L}_{\mathrm{TD}}
+\lambda_{\mathrm{mem}}\mathcal{L}_{\mathrm{mem}}
+\lambda_{\mathrm{KL}}\mathcal{L}_{\mathrm{KL}}
+\lambda_{\mathrm{coord}}\mathcal{L}_{\mathrm{coord}},
\\[3pt]
&\mathcal{L}_{\mathrm{TD}}
=
\Bigl(
r_t+\gamma Q_{\theta^-}^{\mathrm{meta}}(s_{t+1},a_t^\star)
-Q_{\theta}^{\mathrm{meta}}(s_t,a_t)
\Bigr)^2,
\\[3pt]
&\mathcal{L}_{\mathrm{mem}}
=
\Bigl(
Q_{\theta}^{\mathrm{meta}}(s_t,a_t)
-Q_{\mathrm{mem}}(s_t,a_t)
\Bigr)^2,
\\[3pt]
&\mathcal{L}_{\mathrm{KL}}
=
D_{\mathrm{KL}}
\!\left(
\pi_{\theta}(\cdot|s_t)
\,\|\,
\pi_{\mathrm{demo}}(\cdot|s_t)
\right),
\\[3pt]
&\mathcal{L}_{\mathrm{coord}}
=
c_{\mathrm{mem}}
\left\|
\boldsymbol{\omega}_{\theta}(s_t)
-
\boldsymbol{\omega}_{\mathrm{mem}}
\right\|_2^2,
\end{aligned}
\label{eq:manager_loss}
\end{equation}
\endgroup
where \(a_t^\star\) is selected by the online manager and evaluated by the target network. 
The TD term optimizes current meta-level value estimation, the memory term stabilizes learning through historical coordination retrieval, and the coordination term regularizes expert allocation toward reliable historical mixtures under confident memory retrieval. 
Consequently, the manager learns regime-aware expert coordination that jointly incorporates current market observations and historical coordination experience.

\begin{table*}[!h]
\centering
\caption{Overall performance and ablation results of MedalHFT on six cryptocurrency datasets. \textbf{Bold} and \underline{underlined} values denote the best and second-best performance, respectively.}
\label{tab:main_performance}
\fontsize{10pt}{12pt}\selectfont
\begin{threeparttable}
\resizebox{\textwidth}{!}{
\begin{tabular}{lccccc|ccccc|ccccc}
\toprule
\textbf{Dataset} 
& \multicolumn{5}{c}{\textbf{BTC}} 
& \multicolumn{5}{c}{\textbf{BNB}}
& \multicolumn{5}{c}{\textbf{ETH}} \\
\cmidrule(lr){2-6} \cmidrule(lr){7-11} \cmidrule(lr){12-16}
\textbf{Metrics}
& \textbf{TRR(\%)} $\uparrow$ & \textbf{MDD(\%)} $\downarrow$ & \textbf{AVOL(\%)} $\downarrow$ & \textbf{CR} $\uparrow$ & \textbf{ASR} $\uparrow$ 
& \textbf{TRR(\%)} $\uparrow$ & \textbf{MDD(\%)} $\downarrow$ & \textbf{AVOL(\%)} $\downarrow$ & \textbf{CR} $\uparrow$ & \textbf{ASR} $\uparrow$ 
& \textbf{TRR(\%)} $\uparrow$ & \textbf{MDD(\%)} $\downarrow$ & \textbf{AVOL(\%)} $\downarrow$ & \textbf{CR} $\uparrow$ & \textbf{ASR} $\uparrow$ 
\\
\midrule
DDQN 
& -12.164 & 19.581 & 45.091 & -0.621 & -1.008 
& 4.769 & \textbf{5.191} & \underline{16.575} & 0.919 & 0.985 
& 11.472 & \underline{6.889} & \underline{22.127} & 1.665 & 1.720 \\
DDPG 
& -14.310 & 24.913 & \underline{28.970} & -0.574 & -1.868 
& 11.187 & 12.444 & 22.873 & 0.899 & 1.625 
& 12.667 & \textbf{6.646} & 22.256 & 1.906 & 1.878 \\ 
CDQNRP 
& -5.462 & 14.737 & 30.665 & -0.371 & -0.642 
& 9.307 & 16.875 & 23.553 & 0.552 & 1.324 
& 20.520 & 20.184 & 47.128 & 1.017 & 1.388 \\
CLSTM-PPO 
& -4.051 & 13.770 & 32.939 & -0.294 & -0.440 
& 11.310 & 12.546 & 22.950 & 0.901 & 1.636 
& 20.760 & 7.722 & 30.710 & 2.689 & 2.152 \\
MLF 
& -21.704 & 27.390 & \textbf{27.232} & -0.792 & -3.149 
& 1.480 & 14.856 & \textbf{16.044} & 0.099 & -0.321 
& 8.462 & 7.559 & \textbf{19.127} & 1.119 & 1.489 \\
MASA 
& 17.841 & 16.808 & 36.411 & 1.061 & 1.580 
& 13.275 & 12.212 & 22.509 & 1.087 & 1.941 
& 43.521 & 13.460 & 39.645 & 3.233 & 3.194 \\
EarnHFT 
& 38.052 & 16.294 & 60.173 & 2.335 & 1.878 
& 17.087 & \underline{6.175} & 23.346 & 2.767 & 2.368 
& 50.438 & 13.105 & 38.051 & 3.849 & 3.761 \\
MacroHFT 
& \underline{48.166} & \underline{8.924} & 46.890 & \underline{5.397} & \underline{2.938} 
& \underline{56.803} & 9.755 & 46.598 & \underline{5.823} & \textbf{3.383} 
& \underline{68.744} & 14.002 & 45.507 & \underline{4.910} & \underline{4.029 }\\

\cmidrule(lr){1-6} \cmidrule(lr){7-11} \cmidrule(lr){12-16}

Ours 
& \textbf{63.891} & \textbf{7.826} & 50.128 & \textbf{8.164} & \textbf{3.411} 
& \textbf{72.013} & 12.107 & 53.619 & \textbf{5.948} & \underline{3.301} 
& \textbf{104.452} & 14.960 & 53.012 & \textbf{6.982} & \textbf{4.371} \\

Ours {\fontsize{8pt}{7pt}\selectfont w/o MAD} 
& 53.269 & 9.866 & 52.742 & 5.339 & 2.871
& 59.905 & 14.866 & 54.764 & 4.030 & 2.855
& 78.810 & 16.901 & 58.917 & 4.663 & 3.915 \\

Ours {\fontsize{8pt}{7pt}\selectfont w/o Observer} 
& 55.238 & 12.791 & 55.175 & 4.319 & 2.228
& 65.473 & 17.663 & 58.649 & 3.707 & 2.107
& 90.489 & 23.034 & 67.999 & 3.928 & 3.422 \\

Ours {\fontsize{8pt}{7pt}\selectfont w/o Dual-memory}
& 58.972 & 9.214 & 51.306 & 6.400 & 3.086
& 66.847 & 13.426 & 54.281 & 4.978 & 2.946
& 96.318 & 16.742 & 55.384 & 5.753 & 3.882 \\

\midrule
\textbf{Dataset }
& \multicolumn{5}{c}{\textbf{SOL}} 
& \multicolumn{5}{c}{\textbf{LINK}} 
& \multicolumn{5}{c}{\textbf{LTC}} \\
\cmidrule(lr){2-6} \cmidrule(lr){7-11} \cmidrule(lr){12-16}

DDQN 
& 6.181 & 10.417 & 23.077 & 0.593 & 0.911 
& 0.409 & \underline{5.995} & \textbf{7.615} & 0.068 & 0.188 
& 3.004 & 11.217 & \underline{14.273} & 0.268 & 0.727 \\
DDPG 
& -4.043 & 17.514 & 19.778 & -0.231 & -2.137 
& 2.294 & 9.419 & 15.808 & 0.244 & 0.503 
& -13.946 & 24.913 & 29.039 & -0.560 & -1.813 \\
CDQNRP 
& -4.017 & 10.578 & \textbf{14.113} & -0.380 & -1.018 
& -2.268 & 6.801 & 12.112 & -0.378 & -0.664 
& -4.188 & 10.561 & \textbf{14.226} & -0.397 & -1.054 \\
CLSTM-PPO 
& 9.037 & \textbf{8.075} & \underline{18.328} & 1.119 & 1.655 
& 3.915 & \textbf{3.968} & \underline{11.701} & 0.987 & 1.150 
& 6.061 & 10.293 & 22.786 & 0.589 & 0.905 \\
MLF 
& -11.999 & 17.514 & 20.960 & -0.685 & -2.137 
& -21.738 & 27.390 & 27.227 & -0.794 & -3.155 
& -26.411 & 35.426 & 43.561 & -0.746 & -2.467 \\
MASA 
& 8.090 & 13.751 & 24.217 & 0.588 & 1.126 
& 4.533 & 9.739 & 13.994 & 0.465 & 1.110 
& 9.490 & 12.757 & 24.592 & 0.744 & 1.292 \\
EarnHFT 
& 19.803 & \underline{9.720} & 31.481 & 2.037 & 2.011 
& 32.152 & 9.721 & 36.496 & 3.307 & 2.677 
& 11.795 & 8.833 & 20.572 & 1.335 & 1.899 \\
MacroHFT 
& \underline{44.623} & 11.807 & 48.101 & \underline{3.779} & \underline{2.688} 
& \underline{59.132} & 13.803 & 48.643 & \underline{4.283} & \underline{3.347} 
& \underline{28.996} & \underline{7.116} & 38.089 & \underline{4.075} & \underline{2.343}\\

\cmidrule(lr){1-6} \cmidrule(lr){7-11} \cmidrule(lr){12-16}

Ours 
& \textbf{54.871} & 13.682 & 47.257 & \textbf{4.010} & \textbf{3.084} 
& \textbf{71.760} & 15.571 & 53.655 & \textbf{4.609} & \textbf{3.437} 
& \textbf{37.421} & \textbf{6.680} & 29.350 & \textbf{5.602} & \textbf{2.993} \\

Ours {\fontsize{8pt}{7pt}\selectfont w/o MAD} 
& 47.090 & 15.433 & 50.013 & 3.051 & 2.638
& 62.990 & 16.855 & 54.852 & 3.737 & 3.011
& 30.131 & 8.207 & 36.033 & 3.671 & 2.561 \\

Ours {\fontsize{8pt}{7pt}\selectfont w/o Observer} 
& 50.774 & 17.605 & 51.476 & 2.884 & 2.071
& 68.048 & 18.997 & 55.034 & 3.582 & 2.525
& 32.659 & 10.135 & 35.961 & 3.222 & 2.048 \\

Ours {\fontsize{8pt}{7pt}\selectfont w/o Dual-memory}
& 52.116 & 14.742 & 48.306 & 3.535 & 2.791
& 69.024 & 16.428 & 54.107 & 4.202 & 3.149
& 35.204 & 7.394 & 31.218 & 4.761 & 2.742 \\

\bottomrule
\end{tabular}
}
\end{threeparttable}
\end{table*}

\section{Experiment}

\subsection{Experimental Settings}

\noindent\textbf{Datasets:}
Public multi-asset high-frequency cryptocurrency datasets remain limited.
We therefore release a dataset covering six major cryptocurrencies.
For each asset, the dataset contains minute-level trading records together with auxiliary tools for financial data mining and factor construction.
As shown in Appendix~\ref{sec:appendix_overview}, the selected assets exhibit heterogeneous trends, volatility regimes, and liquidity profiles. 
We use data from 2023/01/01--2024/12/25 for training, 2024/12/26--2025/06/18 for validation, and 2025/06/19--2025/12/31 for testing.

\noindent\textbf{Evaluation Metrics:}
To evaluate profitability and stability, we utilize Total Return Rate (TRR). For risk assessment, we calculate Maximum Drawdown (MDD) and Annualized Volatility (AVOL). We adopt Calmar Ratio (CR) and Annualized Sharpe Ratio (ASR) to measure risk-adjusted returns. Detailed calculation formulas are provided in Appendix~\ref{sec:appendix_metrics}.

\noindent\textbf{Experimental Setup:}
Our experiments are conducted on 8 NVIDIA 4090 24G GPUs.
Both expert agents and manager agent are trained for 15 epochs. The transaction fee is set to 0.02\% in accordance with Binance regulations. 
The hidden dimension of the valuation network is set to 64 and the look-back window length of market observer is set to 15 minutes. 
MedalHFT achieves an average single-step inference latency of only $50\,\mathrm{ms}$ with a memory footprint of $0.84\,\mathrm{GB}$, supporting the requirements of real-time HFT.
All experiments are repeated with 5 random seeds, we reported the mean performance metrics.

\noindent\textbf{Compared Baselines:}
We selected eight representative methods, including (1) value-based RL methods: DDQN~\cite{wang2016dueling}, CDQNRP~\cite{zhu2022quantitative}; (2) policy-based RL methods: DDPG~\cite{xiong2018practical}, CLSTM-PPO~\cite{zou2024novel}; (3) two-stage method: MLF~\cite{zhang2025multi}; (4) multi-agent method: MASA~\cite{li2024developing}; (5) hierarchical methods: EarnHFT~\cite{qin2024earnhft}, MacroHFT~\cite{zong2024macrohft}.

\subsection{Overall Performance and Ablation Study}
\label{sec:overall_performance}

\begin{figure}
  \includegraphics[width=\linewidth]{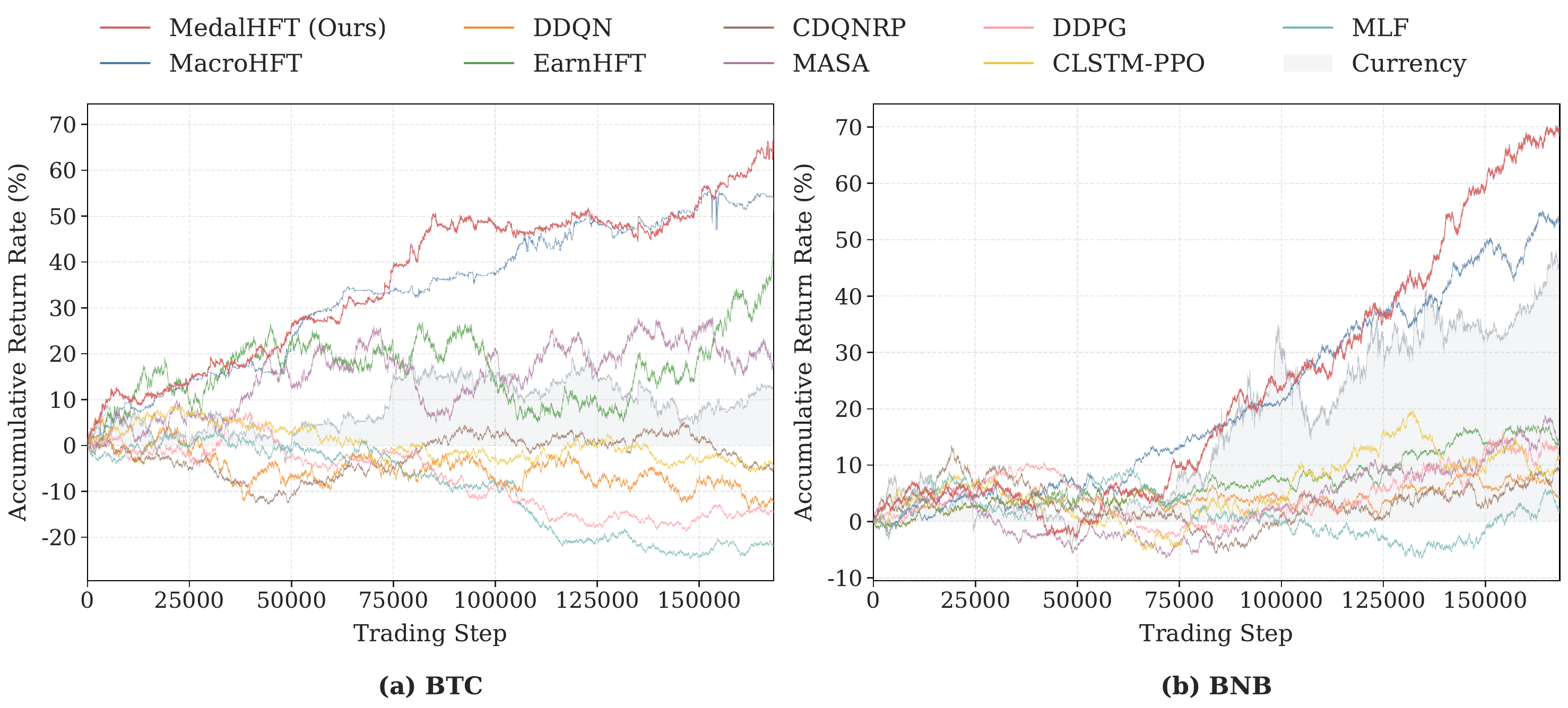}
  \caption{Cumulative return curves in backtesting experiments on BTC and BNB. The gray background indicates the corresponding closing price.}
  \label{fig:backtest1}
\end{figure}

Table~\ref{tab:main_performance} reports profitability, risk, and risk-adjusted performance. 
MedalHFT achieves the highest TRR on all six assets and obtains competitive CR and ASR on most markets, indicating strong profitability. 
The gains are more pronounced on BTC, ETH, and BNB, where dense trading and clearer regime transitions make trend, volatility, and liquidity states easier to separate, allowing MAD to generate more coherent expert-training subsets. 
On noisier or less liquid assets, the improvement remains positive but is less uniform across risk metrics, reflecting the difficulty of learning specialized policies under ambiguous regimes.
Figure~\ref{fig:backtest1} shows the backtesting results, where MedalHFT produces steadier cumulative return curves and faster drawdown recovery. 
The ablation results further validate the three core components. 
Removing MAD consistently reduces TRR, confirming the importance of regime-consistent decomposition for expert specialization. Removing the Market Observer weakens CR and ASR and often increases MDD and AVOL, suggesting that multi-scale frequency-domain context improves trading stability and risk-adjusted execution. Removing the dual-memory module reduces TRR and risk-adjusted metrics, showing that memory-guided coordination helps the manager reuse reliable expert-allocation patterns and improves robustness.
Additional experiments on the impact of temporal window selection are provided in Appendix~\ref{sec:temporal window}.

\subsection{Kernel Combinations in MAD}

Table~\ref{tab:kernel_combinations} compares different kernel choices in MAD. 
The best performance is obtained by using \(L_1\) kernels for trend and volatility, which are computed from close prices, and an \(RBF\) kernel for liquidity, which is derived from trading volume. 
This configuration matches the statistical properties of the corresponding market signals. 
Price-based trend and volatility series are often piecewise smooth but contain abrupt regime shifts; \(L_1\) costs are less sensitive to jumps and heavy-tailed noise, whereas \(L_2\) costs tend to smooth out such discontinuities. 
Liquidity signals are more nonlinear and locally fluctuating due to order-flow imbalance, making the \(RBF\) kernel better suited for capturing local similarity patterns. 
Meanwhile, we analyzed the sensitivity of the MAD module to its key hyperparameters in Appendix~\ref{sec:hyperparameter}.

\begin{table}[tbh]
    \centering
    \caption{Performance comparison of different kernel function combinations for MAD on the BTC dataset.}
    \label{tab:kernel_combinations}
    \fontsize{7pt}{9pt}\selectfont
    \resizebox{\linewidth}{!}{
    \begin{tabular}{ccc|ccccc}
        \toprule
        \multicolumn{3}{c|}{\textbf{Decomposition Kernels}} & \multicolumn{5}{c}{\textbf{Performance Metrics}} \\
        \cmidrule(r){1-3} \cmidrule(l){4-8}
        \textbf{Trend} ($\mathcal{K}_{T}$) & \textbf{Vol} ($\mathcal{K}_{V}$) & \textbf{Liq} ($\mathcal{K}_{L}$) & \textbf{TRR(\%)} $\uparrow$ & \textbf{MDD(\%)} $\downarrow$ & \textbf{AVOL(\%)} $\downarrow$ & \textbf{CR} $\uparrow$ & \textbf{ASR} $\uparrow$ \\
        \midrule
        L1 & L1 & L1 & 59.441 & \textbf{7.016} & \textbf{48.162} & \textbf{8.472} & \underline{2.974} \\
        L1 & RBF & L1 & 57.264 & 14.628 & 58.417 & 3.195 & 1.760 \\
        L1 & RBF & RBF & 58.766 & 11.229 & 56.330 & 5.233 & 2.013 \\
        L2 & L1 & L1 & 58.378 & 8.462 & 53.891 & 6.899 & 2.370 \\
        L2 & L1 & RBF & \underline{59.446} & 7.895 & 51.473 & 7.530 & 2.845 \\
        L2 & RBF & L1 & 46.921 & 12.409 & 57.008 & 3.78 & 1.528   \\
        L2 & RBF & RBF & 49.574 & 15.637 & 62.840 & 3.170 & 1.319 \\
        \midrule
        \textbf{L1} & \textbf{L1} & \textbf{RBF} & \textbf{63.891} & \underline{7.826} & \underline{50.128} & \underline{8.164} & \textbf{3.411} \\
        \bottomrule
    \end{tabular}
    }
\end{table}

\subsection{Analysis of Expert Coordination}

\begin{figure}
  \includegraphics[width=\linewidth]{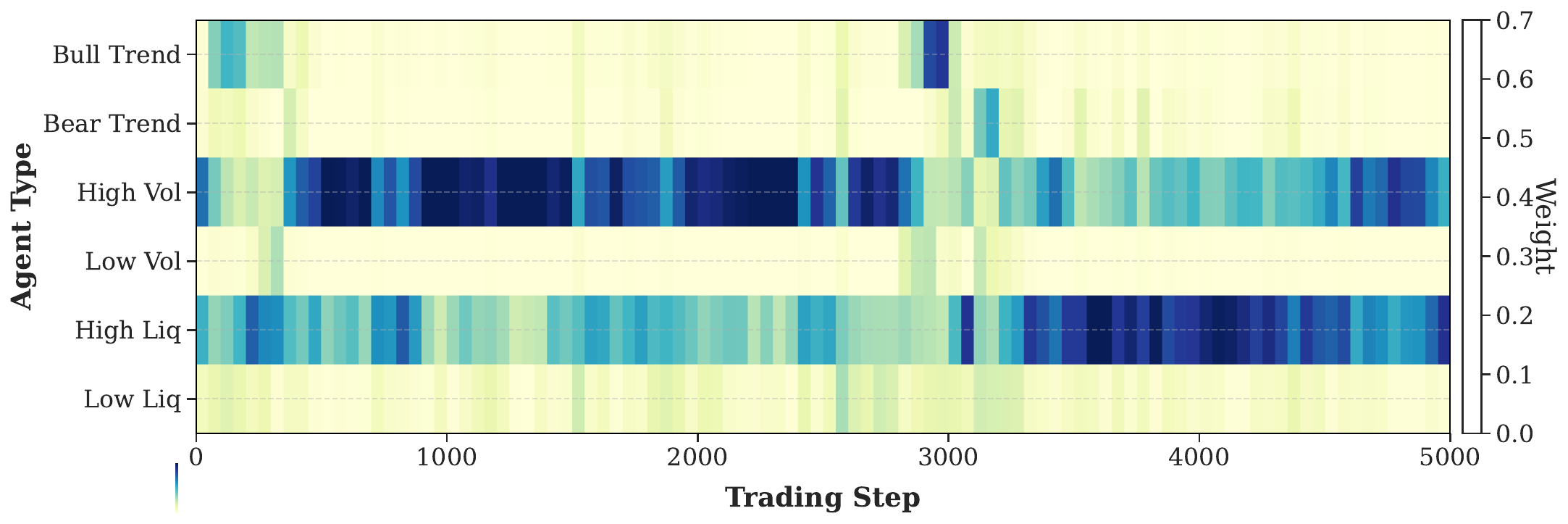}
  \caption{Visualization of the Manager agent’s dynamic weight allocation across six expert agents on the BTC dataset. 
  }
  \label{fig:manager_weight}
\end{figure}

Figure~\ref{fig:manager_weight} shows that the manager assigns expert weights in a state-dependent manner rather than using static or uniform aggregation. Experts trained for high-volatility regimes receive larger weights during periods of intensified price movement, while liquidity-oriented experts are emphasized when price changes are smoother but directionally persistent. This pattern suggests that the manager learns to map market conditions to selective expert activation. To assess the contribution of domain-specific expertise and the effectiveness of expert coordination, we conduct an ablation study over representative expert combinations, as summarized in Table~\ref{tab:conbinations}.
In Appendix~\ref{sec:Correlations}, we demonstrated the effectiveness of the manager by quantitatively calculating the correlation coefficient between manager weighting and market conditions.

\begin{table}
\centering
\caption{Different combinations of expert agents on BTC}
\label{tab:conbinations}
\fontsize{8pt}{10pt}\selectfont
\resizebox{\linewidth}{!}{
\begin{tabular}{l|cccccc|cccc}
\toprule
\multirow{2}{*}{\textbf{Type}} & \multicolumn{6}{c|}{\textbf{Combinations}} 
& \multicolumn{4}{c}{\textbf{Metrics}}\\
\cmidrule(lr){2-7}\cmidrule(lr){8-11}
& \textbf{Bull} & \textbf{Bear} & \textbf{High Vol} & \textbf{Low Vol} & \textbf{Strong Liq} & \textbf{Weak Liq} & \textbf{TRR} & \textbf{MDD}  & \textbf{CR} & \textbf{ASR} \\
\midrule
\multirow{3}{*}{Single-Agent}  
 & \yes & \no & \no & \no & \no & \no 
 & -38.113 & 18.901 & -2.016 & -4.857 \\
 & \no & \no & \yes & \no & \no & \no 
 & 18.906 & 15.477 & 1.22 & -1.288 \\
 & \no & \no & \no & \no & \yes & \no 
 & 4.717 & \underline{10.661} & 0.442 & 0.803 \\
\midrule
Double-Agent & \no & \no & \yes & \no & \yes & \no 
 & 26.099 & 14.510 & 1.799 & 0.280 \\
\midrule
Triple-Agent & \yes & \no & \yes & \no & \yes & \no 
 & 35.172 & 12.052 & 2.918 & 1.738 \\ 
\midrule
Quadra-Agent & \no & \no & \yes & \yes & \yes & \yes 
 & \underline{49.622} & 11.410 & \underline{4.349} & \underline{2.439} \\ 
\midrule
MedalHFT & \yes & \yes & \yes & \yes & \yes & \yes 
& \textbf{63.891} & \textbf{7.826} & \textbf{8.164} & \textbf{3.411} \\ 
\bottomrule
\end{tabular}
}
\end{table}

\subsection{Transferability Study}

\begin{figure}[tbh]
  \includegraphics[width=\linewidth]{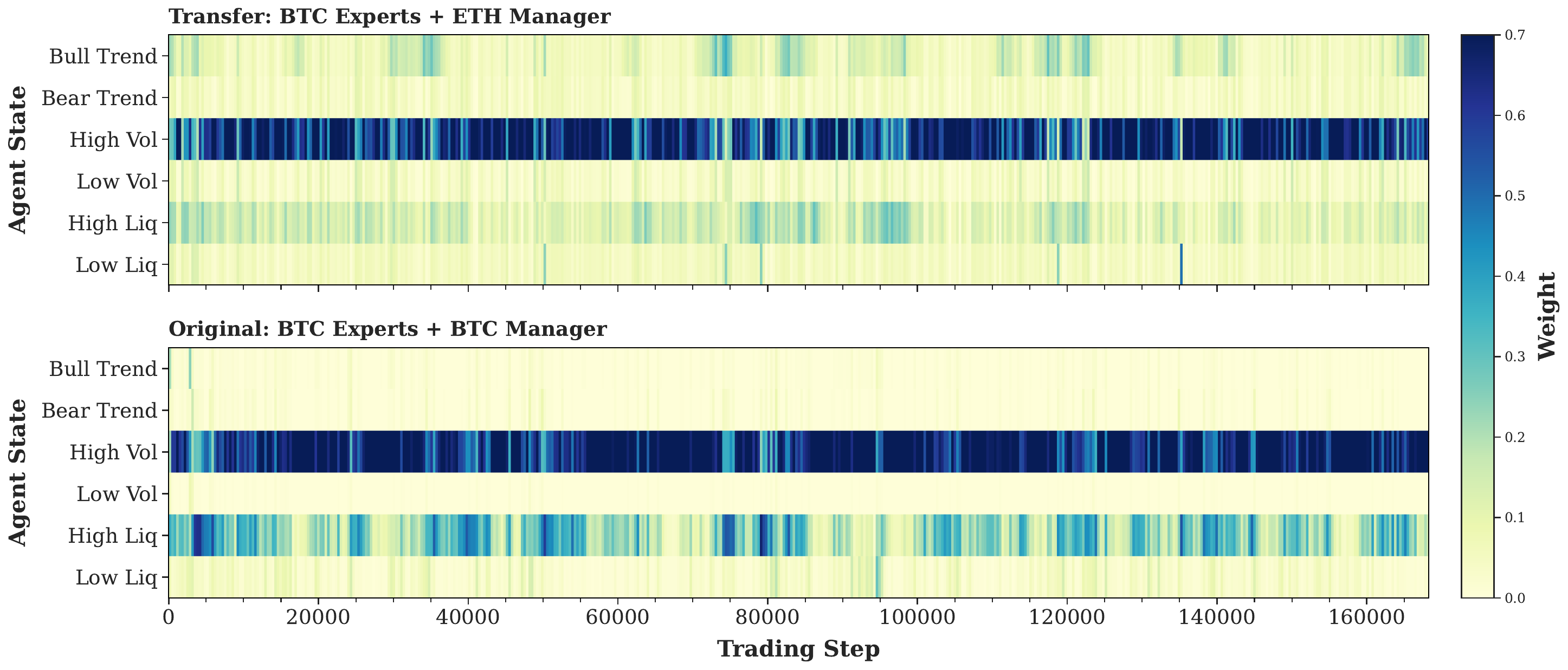}
  \caption{Visualization of the dynamic weight allocation strategies. The top panel displays the weight distribution of the transfer learning setting, while the bottom panel presents the original in-domain setting. \textit{Vol} denotes Volatility, and \textit{Liq} denotes Liquidity.}
  \label{fig:transfer_weight}
\end{figure}

We evaluate cross-domain transferability by training expert and manager agents on different assets. As shown in Table~\ref{tab:transfer_learning}, transfer performance is asymmetric across hierarchy levels. Transferring the manager while retraining target-asset experts causes only mild degradation, whereas transferring experts substantially reduces TRR and ASR. This indicates that experts capture asset-specific price dynamics and microstructure patterns from MAD-based partitions, while the manager learns a more transferable coordination rule over expert outputs.
Figure~\ref{fig:transfer_weight} provides additional evidence. Volatility-oriented experts dominate in both settings, while the ETH-trained manager assigns larger weights to the Bull Trend expert, suggesting the transfer of ETH-specific market priors.

\begin{table}[tbh]
    \centering
    \caption{Transfer learning performance evaluated on the BTC target domain under different source-domain configurations for Expert and Manager agents.}
    \label{tab:transfer_learning}
    \fontsize{7pt}{9pt}\selectfont
    \resizebox{\linewidth}{!}{
    \begin{tabular}{cc|c|ccccc}
        \toprule
        \multicolumn{2}{c|}{\textbf{Source Domain}} & \textbf{Target} & \multicolumn{4}{c}{\textbf{Performance Metrics}} \\
        \cmidrule(r){1-2} \cmidrule(l){4-8}
        \textbf{Expert} & \textbf{Manager} & \textbf{Domain}
        & \textbf{TRR(\%)} $\uparrow$ 
        & \textbf{MDD(\%)} $\downarrow$ 
        & \textbf{AVOL(\%)} $\downarrow$ 
        & \textbf{CR} $\uparrow$ 
        & \textbf{ASR} $\uparrow$ \\
        \midrule
        ETH & ETH & BTC & -25.209 & 29.551 & 78.851 & -0.853 & -3.418 \\
        ETH & BTC & BTC & -5.176  & 13.570 & 64.019 & -0.381 & -1.346 \\
        BTC & ETH & BTC & 23.063  & 10.891 & 60.493 & 2.118  & 0.742 \\
        \midrule
        \textbf{BTC} & \textbf{BTC} 
        & BTC & \textbf{63.891} & \textbf{7.826} & \textbf{50.128} & \textbf{8.164} & \textbf{3.411} \\
        \bottomrule
    \end{tabular}
    }
\end{table}

\subsection{Case Study (RQ5)}
\label{sec:case_study}

\begin{figure}[tbh]
  \includegraphics[width=\linewidth]{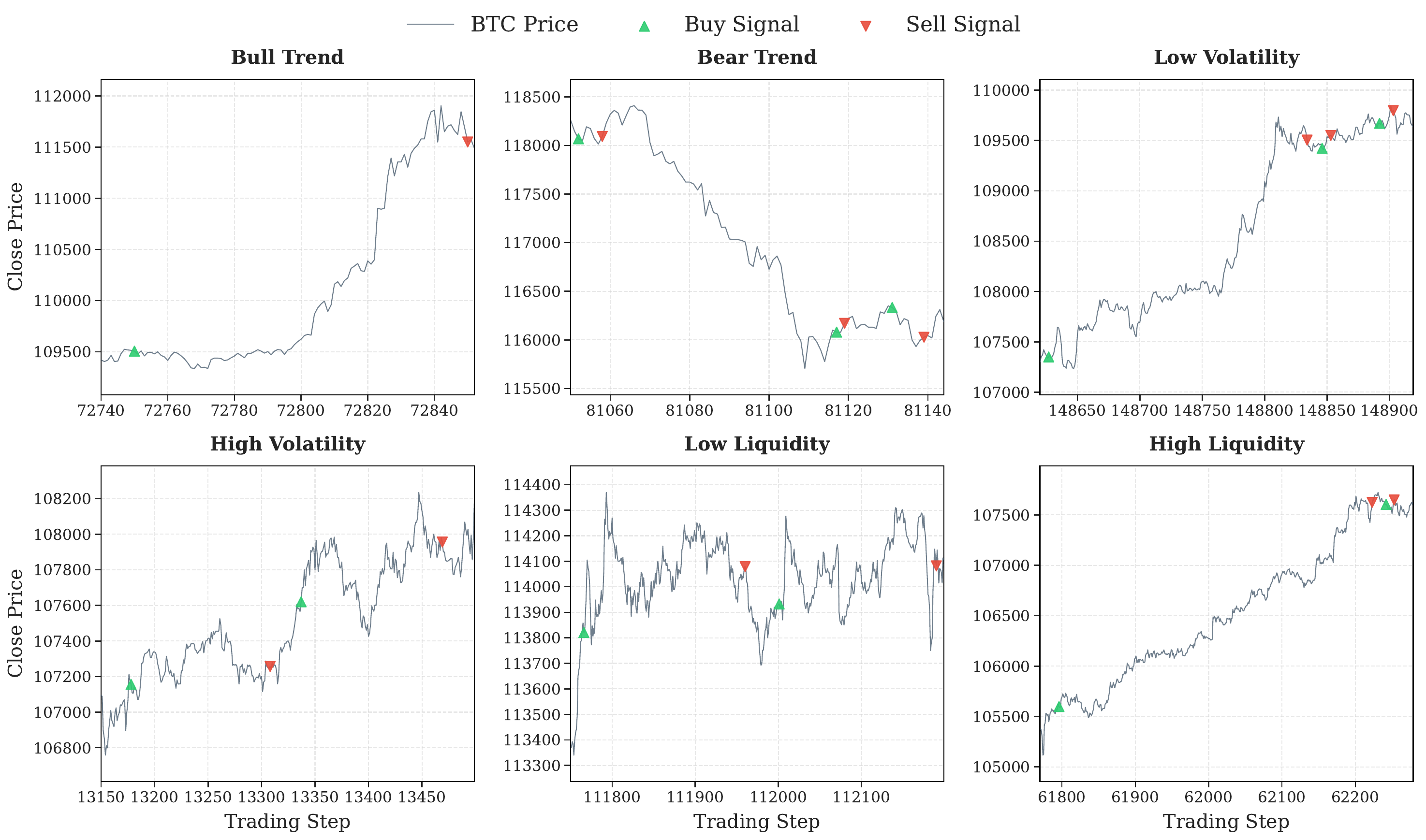}
  \caption{The figure visualizes the MedalHFT’s actions under diverse conditions.}
  \label{fig:trade_behavior}
\end{figure}

\begin{figure}[h]
    \centering
    \includegraphics[width=0.85\linewidth]{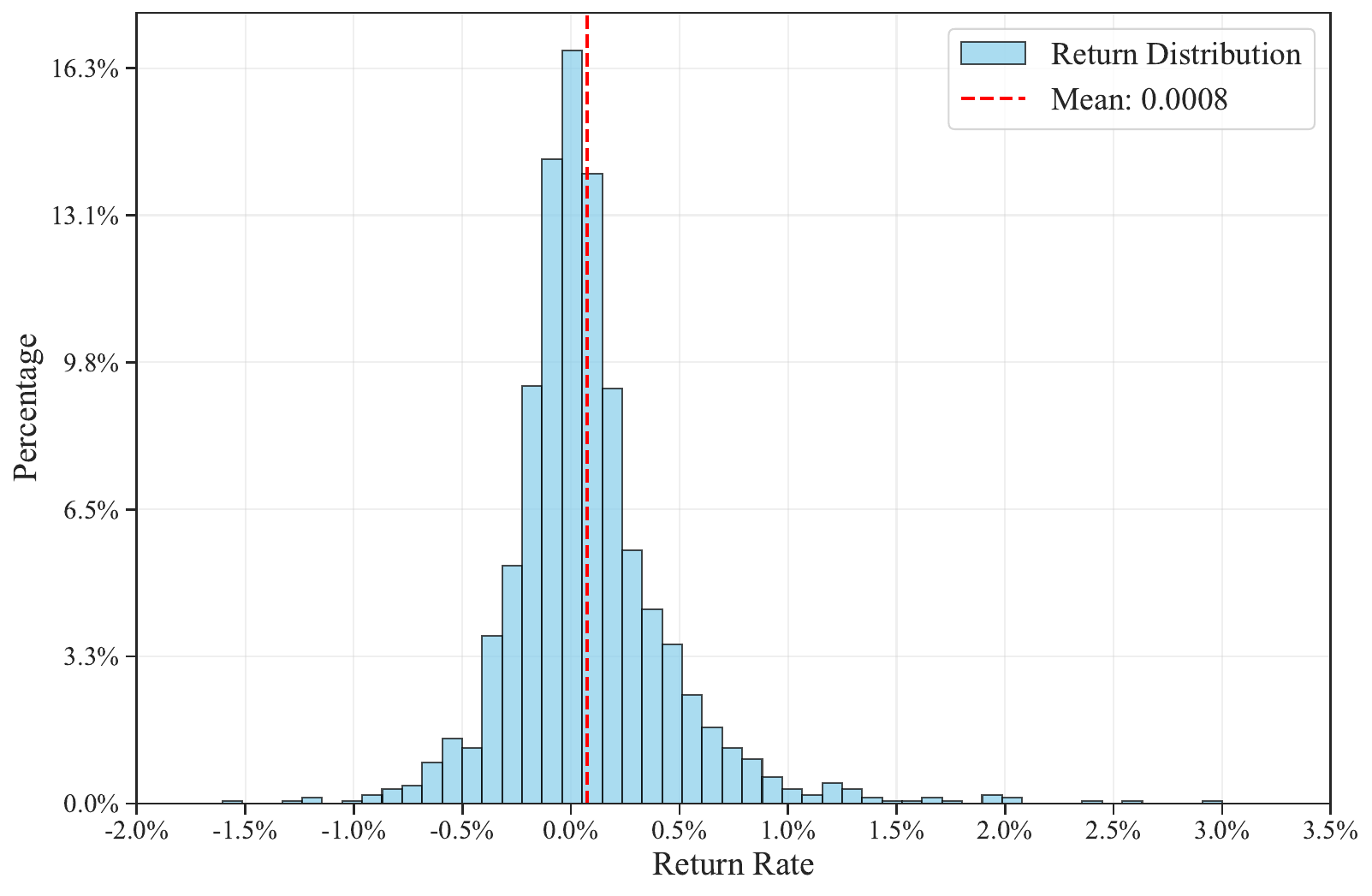}
    \caption{Histogram of per-period return rates on BTC.}
    \label{fig:Return_Distribution}
\end{figure}

\begin{figure}[!h]
  \includegraphics[width=0.95\linewidth]{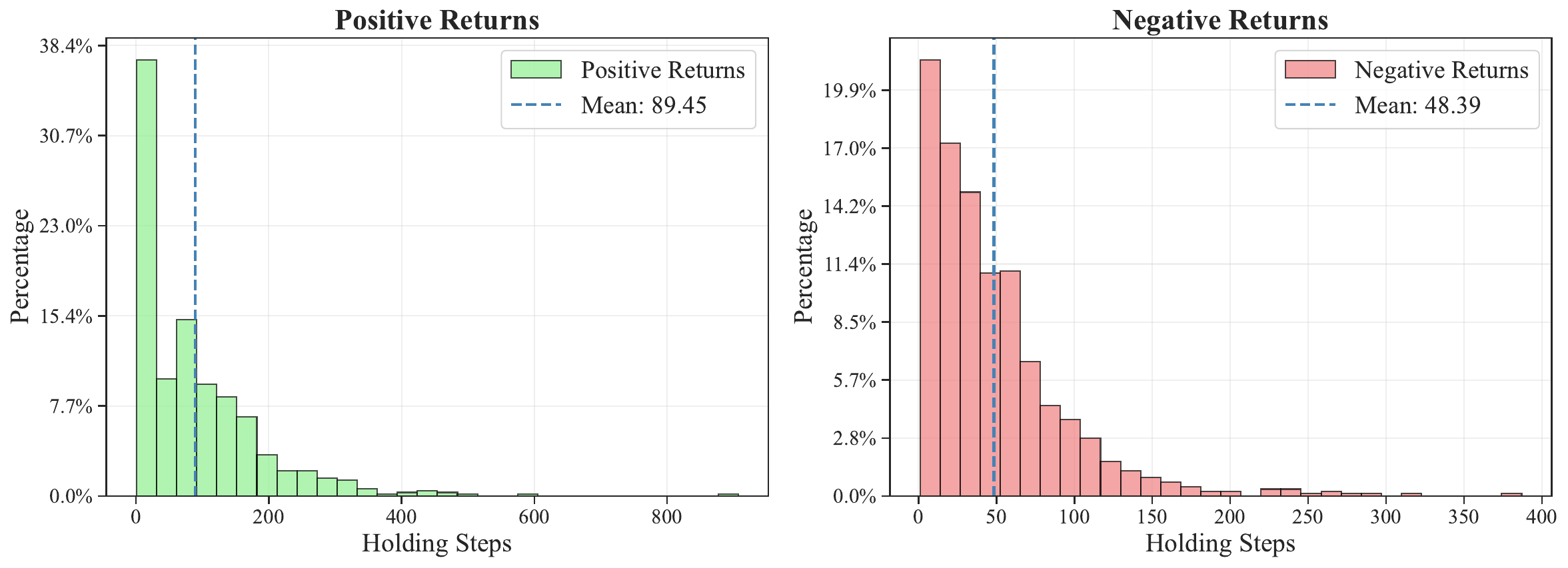}
  \caption{Histograms of position holding durations on BTC, separated by profitable (left) and loss-making (right) trades.}
  \label{fig:Holding_steps}
\end{figure}

Figure~\ref{fig:trade_behavior} shows that MedalHFT makes state-aware trading decisions rather than following a mechanical trading pattern. 
In bullish regimes, it enters positions early and exits near local peaks, while in bearish regimes it reduces entry frequency to control downside risk. 
Under low volatility, the agent shortens holding periods to preserve capital flexibility; under high volatility or low liquidity, it trades more selectively. 
Figure~\ref{fig:Return_Distribution} and Figure~\ref{fig:Holding_steps} further report the distributions of per-trade returns and holding durations. The results show that MedalHFT’s superior performance is driven by the accumulation of stable profits rather than high-risk trades.
Additional evidence is provided by the analysis of turnover ratio in Appendix~\ref{sec:turnover}.

\section{Conclusion}
We propose MedalHFT, a hierarchical reinforcement learning framework for HFT. 
Empirical results show that regime-consistent decomposition improves expert specialization, while frequency-domain market context strengthens expert and manager decisions. 
The dual-memory module further stabilizes expert aggregation by retrieving recent coordination evidence and persistent cross-regime allocation patterns. A series of experiments demonstrate that MedalHFT achieves stable profitability. We will also release a multi-asset, multi-scale high-frequency cryptocurrency dataset with factor mining tools to support HFT research.

\appendix

\section{Dataset Information}

\subsection{Technical Indicators}\label{sec:appendix_indicators}

We construct four groups of market features to capture liquidity, order flow, price dynamics, and market regimes.

\noindent \textbf{{(1) Order-book structure:}}
Features from the top-five limit order book levels characterize static liquidity and supply--demand asymmetry.
\begin{itemize}[leftmargin=1.2em, itemsep=0.1em]
    \item \textbf{wap\_1, wap\_2}: Level-1 and Level-2 weighted average prices as local fair-price estimates.
    \item \textbf{wap\_balance}: Cross-level discrepancy between the WAPs.
    \item \textbf{price\_spread}: Relative bid--ask spread.
    \item \textbf{buy/sell\_spread}: Price dispersion from the best quote to the fifth level.
    \item \textbf{buy/sell\_volume}: Aggregated bid/ask depth over the top-five levels.
    \item \textbf{volume\_imbalance}: Normalized imbalance between bid and ask depths.
    \item \textbf{buy/sell\_vwap}: Depth-weighted bid/ask price placement.
\end{itemize}
\noindent \textbf{{(2) Multi-scale trading flow:}}
For each $\tau \in \{1,3,5\}$ minute window, flow features describe short-term pressure.
\begin{itemize}[leftmargin=1.2em, itemsep=0.1em]
    \item \textbf{$\tau$min\_volume}: Total traded volume in base and quote units.
    \item \textbf{$\tau$min\_taker\_buy\_vol}: Aggressive buy volume initiated by takers.
    \item \textbf{$\tau$min\_buy\_vol\_ratio}: Share of taker-buy volume in total volume.
    \item \textbf{$\tau$min\_flow\_imbalance}: Net active order-flow pressure.
\end{itemize}
\noindent \textbf{{(3) Intra-period price dynamics:}}
Candlestick-based features over $\tau \in \{1,3,5\}$ minutes summarize price formation.
\begin{itemize}[leftmargin=1.2em, itemsep=0.1em]
    \item \textbf{$\tau$min\_klen}: Normalized candle body length.
    \item \textbf{$\tau$min\_kmid}: Relative body position within the high--low range.
    \item \textbf{$\tau$min\_kup}: Normalized upper shadow, indicating upside rejection.
    \item \textbf{$\tau$min\_klow}: Normalized lower shadow, indicating downside support.
    \item \textbf{$\tau$min\_ksft}: Inter-bar price shift relative to the previous close.
\end{itemize}
\noindent \textbf{{(4) Market regimes:}}
Regime features provide longer-horizon temporal context.
\begin{itemize}[leftmargin=1.2em, itemsep=0.1em]
    \item \textbf{log\_return\_*}: Log returns of granular price components to reduce non-stationarity.
    \item \textbf{*\_trend\_60}: Short-window trend slopes of prices, spreads, VWAPs, and volumes.
    \item \textbf{trend\_360}: Long-horizon directional price trend.
    \item \textbf{vol\_360}: Realized volatility over a long rolling window.
    \item \textbf{liq\_360}: Long-horizon liquidity baseline.
\end{itemize}

\subsection{Dataset Overview}\label{sec:appendix_overview}

Table~\ref{tab:dataset daily information} shows that our dataset covers cryptocurrencies with diverse capitalization, liquidity, volume, and volatility profiles.

\begin{table}[h]
    \centering
    \caption{Examples of key metrics in our cryptocurrency dataset. FDV denotes Fully Diluted Valuation. All metrics are based on the data from December 31, 2025. The Change rate represents the cumulative change for the year 2025.}
    \fontsize{8}{13}\selectfont 
    \resizebox{\linewidth}{!}{
    \begin{tabular}{c >{\centering\arraybackslash}p{1.5cm} c c c c}
        \hline
        \textbf{Currency} & \textbf{Market cap} & \textbf{Volume} & \textbf{FDV} & \textbf{Total supply} & \textbf{Change rate} \\
        \hline
        BTCUSDT  & 1.74T & 37.86B & 1.83T & 19.96M & -6.5\% \\ 
        \hline
        ETHUSDT  & 355.44B & 20.67B & 355.54B & 120.69M & -13.9\% \\
        \hline
        BNBUSDT & 117.42B & 2.07B & 117.42B & 137.73M & 22.3\% \\ 
        \hline
        SOLUSDT & 69.75B & 3.35B & 76.49B & 617.27M & -35.6\% \\
        \hline
        LINKUSDT & 8.74B & 337.50M & 12.35B & 1B & -41.7\% \\
        \hline
        LTCUSDT & 5.99B & 319.0M & 6.55B & 84M & -23.4\% \\
        \hline
    \end{tabular}
    }
    \label{tab:dataset daily information}
\end{table}

\section{Experimental Results}

\subsection{Detailed Definition of Evaluation Metrics}
\label{sec:appendix_metrics}

Let $V_t$ denote the portfolio value at time step $t \in \{0, \dots, T\}$. The single-step return is defined as $r_t = (V_t - V_{t-1}) / V_{t-1}$, and $\bar{r} = \mathbb{E}[r_t]$ denotes the average return. Let $N$ represent the annualization factor. We define the return standard deviation as $\sigma_r = \mathrm{std}(r_t)$ and the downside deviation as $\sigma_{down} = \mathrm{std}(\min(0, r_t))$. The evaluation metrics are formalized in Table~\ref{tab:metrics_def}.

\begin{table}[!htbp]
\centering
\footnotesize
\setlength{\tabcolsep}{2pt}
\renewcommand{\arraystretch}{1.5}
\caption{Detailed Definitions of Evaluation Metrics.}
\label{tab:metrics_def}
\resizebox{\linewidth}{!}{
\begin{tabularx}{\columnwidth}{@{} l X c @{}}
\toprule
\textbf{Metric} & \multicolumn{1}{c}{\textbf{Description}} & \textbf{Formula} \\
\midrule
\textbf{TRR} & 
\textbf{Total Return Rate.} Measures the absolute accumulative percentage growth of the portfolio value. & 
$ \frac{V_T - V_0}{V_0} $ \\

\textbf{MDD} & 
\textbf{Maximum Drawdown.} Represents the worst-case scenario, measuring the largest peak-to-trough decline. & 
$ \max_{t} D_t $ \\

\textbf{AVOL} & 
\textbf{Annualized Volatility.} Quantifies the stability of the strategy by calculating the standard deviation of returns. & 
$ \sqrt{N} \cdot \sigma_{r} $ \\

\textbf{CR} & 
\textbf{Calmar Ratio.} Measures the return relative to the maximum drawdown risk. & 
$ \frac{\mathbb{E}[r_t]}{|\mathrm{MDD}|} $ \\

\textbf{ASR} & 
\textbf{Annualized Sharpe Ratio.} Evaluates the risk-adjusted return by comparing the annualized excess return to the total volatility. & 
$ \frac{N \cdot \mathbb{E}[r_t]}{\mathrm{AVOL}} $ \\

\bottomrule
\end{tabularx}
}
\end{table}

\subsection{Impact of Multi-Scale Temporal Windows}
\label{sec:temporal window}

The selection of 1/3/5-minute temporal scales is motivated by the short signal half-life. Short-term momentum, volatility bursts, and liquidity imbalance typically evolve within narrow horizons, making nearby temporal scales more effective for capturing fine-grained microstructure dynamics. 
In contrast, longer windows may smooth transient signals and introduce temporal lag, reducing responsiveness to rapidly changing market regimes.
To validate this design, we evaluate larger temporal windows. As shown in Table~\ref{tab:timescale}, performance consistently deteriorates as the temporal horizon increases.

\begin{table}[h]
\caption{Performance comparison under different temporal scales.}
\centering
\fontsize{7pt}{9pt}\selectfont
\resizebox{\linewidth}{!}{
\begin{tabular}{c|ccccc}
\hline
Time Scale (mins) & TRR (\%) & MDD (\%) & AVOL (\%) & CR & ASR \\
\hline
5  & \textbf{63.891} & \textbf{7.826} & \textbf{50.128} & \textbf{8.164} & \textbf{3.411} \\
15 & 53.612 & 10.284 & 55.062 & 5.213 & 2.948 \\
30 & 46.871 & 13.147 & 58.927 & 3.565 & 2.416 \\
60 & 40.382 & 15.986 & 63.108 & 2.526 & 1.984 \\
\hline
\end{tabular}
}
\label{tab:timescale}
\end{table}

\subsection{Hyperparameter Analysis of MAD}
\label{sec:hyperparameter}

\begin{figure}[h]
    \centering
    \includegraphics[width=\linewidth]{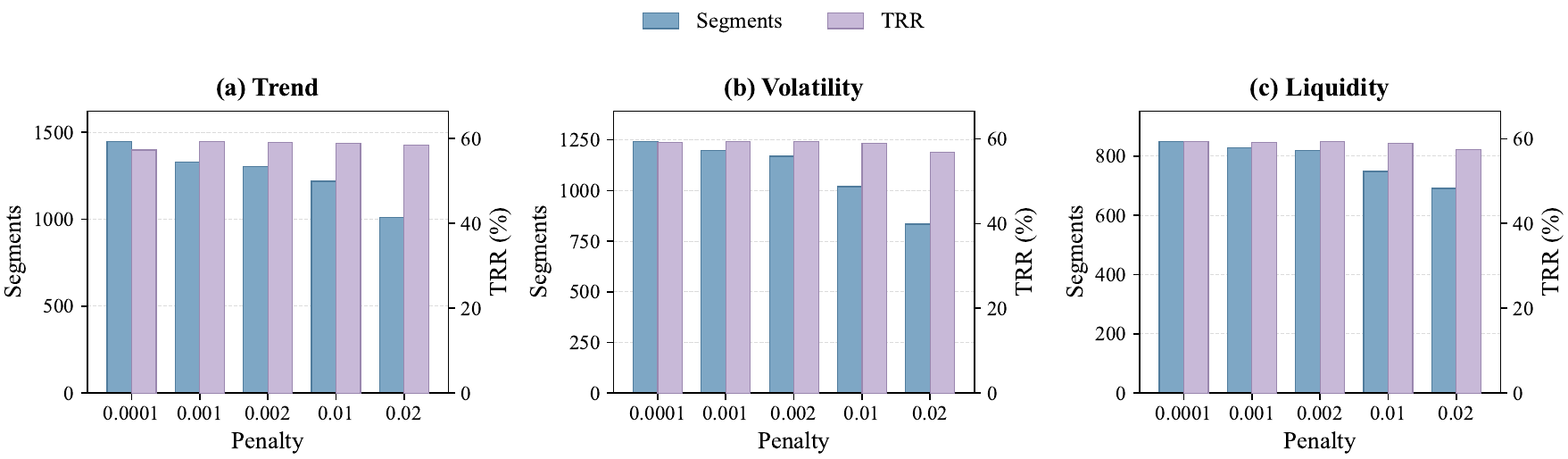}
    \caption{
    Effect of the penalty parameter $\lambda$ in MAD on the BTC dataset. Using an $L_1$ kernel for trend, volatility, and liquidity decomposition, the figure reports the number of induced segments and TRR. 
    }
    \label{fig:penalty}
\end{figure}

\begin{figure}[h]
    \centering
    \includegraphics[width=\linewidth]{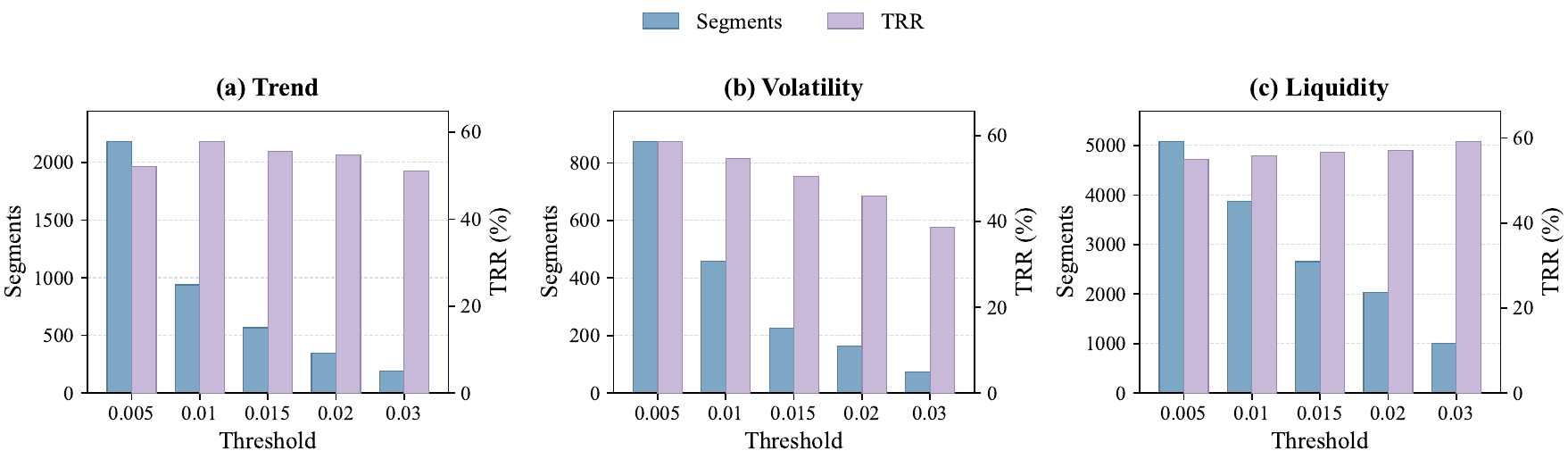}
    \caption{
    Effect of the parameter $\theta_{\mathrm{avg}}$ in MAD on the BTC dataset.
    Using an $L_1$ kernel for trend, volatility, and liquidity decomposition,
    the figure reports the number of induced segments and TRR.
    }
    \label{fig:threshold}
\end{figure}

We evaluate the sensitivity of MAD to two key hyperparameters on BTC: the PELT penalty coefficient \(\lambda\) and the merging threshold \(\theta_{\mathrm{avg}}\). Trend, volatility, and liquidity are decomposed with the \(L_1\) kernel. Figures~\ref{fig:penalty} and~\ref{fig:threshold} report the number of segments and TRR under different settings. Larger \(\lambda\) or \(\theta_{\mathrm{avg}}\) produces fewer segments and coarser market partitions. TRR follows a non-monotonic pattern: small values cause over-segmentation, yielding short and fragmented training subsets that weaken expert learning; overly large values merge distinct regimes and suppress local market dynamics.

\subsection{Alignment Between Expert Weights and Market Regimes}
\label{sec:Correlations}

We examine whether the Manager assigns expert weights consistently with the market regimes identified by MAD. We use \(L_1\) kernel for trend and volatility and an RBF kernel for liquidity. Table~\ref{tab:Correlations} reports correlations between each regime indicator and its corresponding expert weight:
\begin{equation}
\small
\begin{aligned}
\rho_{\mathrm{pearson}}
&=
\frac{\sum_{t=1}^{T}(\omega_t-\bar{\omega})(r_t-\bar{r})}
{\sqrt{\sum_{t=1}^{T}(\omega_t-\bar{\omega})^2}
 \sqrt{\sum_{t=1}^{T}(r_t-\bar{r})^2}},\\
\rho_{\mathrm{spearman}}
&=
\rho_{\mathrm{pearson}}
\!\left(
\mathrm{rank}(\omega_t),
\mathrm{rank}(r_t)
\right),
\end{aligned}
\end{equation}
where \(\omega_t\) and \(r_t\) denote the expert weight and regime indicator at time \(t\), respectively.
Volatility and liquidity experts exhibit stronger correlations with their corresponding regimes, showing that the Manager increases their weights under relevant market conditions. The weaker alignment of trend experts suggests that instantaneous trend labels are less dominant in minute-level execution. These results indicate that the Manager performs regime-consistent coordination rather than static expert averaging.

\begin{table}[tbh]
\centering
\caption{
Pearson and Spearman correlations between expert agent weights and corresponding market states on BTCUSDT.
}
\label{tab:Correlations}
\fontsize{13pt}{17pt}\selectfont
\resizebox{\linewidth}{!}{
\begin{tabular}{c|cccccc}
\toprule
\multirow{2}{*}{\textbf{Metrix}} & \multicolumn{6}{c}{\textbf{Market State}} 
\\
\cmidrule(lr){2-7}
& \textbf{Bull} & \textbf{Bear} & \textbf{High Vol} & \textbf{Low Vol} & \textbf{Strong Liq} & \textbf{Weak Liq}\\
\midrule
Spearman Correlation & 0.026 & 0.024 & 0.387 & 0.345 & 0.228 & 0.203
\\
Pearson Correlation & 0.008 & 0.003 & 0.037 & 0.026 & 0.021 & 0.024
\\
\bottomrule
\end{tabular}
}
\end{table}

\subsection{Turnover Ratio Analysis}
\label{sec:turnover}

MedalHFT operates in a single-asset minute-level setting, we therefore define turnover as the fraction of consecutive steps with directional reversals.
Table~\ref{tab:turnover} reports the turnover ratio.
The relatively low turnover rates indicate that the policy maintains directional exposure over multiple consecutive steps rather than reversing positions at every minute, suggesting stable policy.

\begin{table}[tbh]
\caption{Turnover ratio across six cryptocurrency markets.}
\centering
\setlength{\tabcolsep}{5pt}
\begin{tabular}{c|cccccc}
\hline
Asset & BTC & BNB & ETH & LINK & LTC & SOL \\
\hline
Turnover (\%) & 3.08 & 3.19 & 4.13 & 6.11 & 3.75 & 5.83 \\
\hline
\end{tabular}
\label{tab:turnover}
\end{table}

\clearpage

\bibliographystyle{ACM-Reference-Format}
\bibliography{references}

\end{document}